\documentclass[reprint,aps,showkeys,nofootinbib,natbib]{revtex4-2}

\usepackage{graphicx}
\usepackage{dcolumn}
\usepackage{amsmath}
\usepackage{amssymb}
\usepackage{amsfonts}
\usepackage{amsthm} 
\usepackage{bm}
\usepackage{hyperref}
\usepackage{resizegather}
\usepackage{caption}
\usepackage[british]{babel}
\usepackage{physics}
\usepackage{esint}
\usepackage{color}
\usepackage{ulem}
\usepackage{cancel}
\usepackage[export]{adjustbox}
\usepackage[newitem,newenum,defblank]{paralist}

\newcommand{\lmatt}{\mathcal{L}_\text{matt}}

\begin{document}

\title{Relativistic p-Poisson Gravity from Pure Torsion: Implications
for Galactic Dynamics}
\author{Sergio Mendoza}
\email{sergio@astro.unam.mx}
\affiliation{Instituto de Astronom\'{\i}a, Universidad Nacional Aut\'onoma de M\'exico, Ciudad Universitaria 04510, M\'exico}

\author{Sarah\'{\i} Silva}
\email{sgarcia@astro.unam.mx}
\affiliation{Instituto de Astronom\'{\i}a, Universidad Nacional Aut\'onoma de M\'exico, Ciudad Universitaria 04510, M\'exico}

\date{\today}

\begin{abstract}
  We demonstrate the existence of a relativistic theory of gravity within
the teleparallel framework (based on pure torsion), whose weak-field limit
recovers the non-relativistic $p$-Poisson action and field equation. In
particular, the case $p=2$ recovers Newtonian gravity, whereas $p=3$
reproduces the dynamics associated with the deep-field regime of Modified
Newtonian Dynamics (MOND). The Lagrangian density, expressed in terms of
the torsion scalar $T$, is given by $f(T) \propto - |T|^{p/2}$. Depending on
the parameter $p$, this formulation provides a natural extension of general
relativity within the teleparallel framework and establishes a connection
between Newtonian gravity and MOND-like modified gravity theories.
\end{abstract}

\maketitle

\section{Introduction}
\label{sec:intro}

  For the case of a non-relativistic scalar potential \( \phi \) that is
to describe Newtonian gravity, the following effective action is
required:
  
\begin{equation}
    S = -\frac{1}{2 \chi}\int 
    |\nabla\phi|^2 \, \mathrm{d}^3x  -\int 
      \rho\phi \, \mathrm{d}^3x,
\label{dirichlet}
\end{equation}

\noindent where  \( \rho \) is the matter density and the coupling
constant \( \chi = 4 \pi G \), with \( G \)
Newton's constant of gravity.  In potential theory, the first integral on the right-hand side
of the previous equation~\eqref{dirichlet} is called the Dirichlet
integral or Dirichlet's energy. The null variations of the previous
effective action~\eqref{dirichlet} yields Poisson's equation:

\begin{equation}
  \nabla^2 \phi = 4 \pi G \rho,
\label{poisson}
\end{equation}

\noindent which is the fundamental equation in Newtonian gravity.
One of the great
successes of Einstein's theory of gravity is that the effective 
Hilbert action:

\begin{equation}
  \mathcal{S} =  - \frac{ c^4 }{ 16 \pi G } \int{ R\, \sqrt{-g}\,
  \mathrm{d}^4 x } - \int{ \lmatt \,  \sqrt{-g} \, \mathrm{d}^4 x },
\label{hilbert}
\end{equation}

\noindent where \( c \) stands for the velocity of light, \( R \) the
Ricci scalar, \( \lmatt \) the matter Lagrangian, which for a perfect
fluid is given by the total energy density -rest mass density plus pure
internal energy density- according to the results in
\cite{sarahi01,sarahi02,sarahi03}, converges to the
action~\eqref{dirichlet} in the weak-field limit of approximation.  Here and in what follows we use
the standard Landau-Lifshitz signature (\(+,-,-,-\)) for the metric tensor
and so in the weak-field limit of approximation  
\( R^{(2)} \approx  - ( 2 / c^2 ) \nabla^2 \phi \)  which corresponds to
second perturbation order\footnote{We use the
standard~\cite{will1981theory} Parametrised Post Newtonian (PPN) notation to approximate
the order of physical quantities in powers of the velocity of light \( c
\).  As such, the notation \( \mathcal{O}(n) := \mathcal{O}(1/c^n) \). }
in \( 1 / c \), since at perturbation order \( \mathcal{O}(2) \),
the weak-field isotropic metric is given by~\cite{will1981theory}:

\begin{equation}
  \mathrm{d} s^2 = \left( 1 + \frac{ 2 \phi }{ c^2 }  \right) c^2 
    \mathrm{d} t^2 - \left( 1 - \frac{ 2 \psi }{ c^2 } \right)
    \mathrm{d}x^k \mathrm{d}x_k,
\label{isotropic}
\end{equation}

\noindent and in what follows we assume that the scalar potential
\( \psi = \gamma \phi \), 
with a first Parametrised Post Newtonian (PPN) parameter \(
\gamma = 1\), in accordance with observations and with the Schwarzschild
solution of standard general relativity.  In other words, since \( \psi =
\phi \), space and time are warped in the same manner. In the case of dust, \(
\lmatt = \rho c^2 \) and so the Hilbert action becomes effectively the
non-relativistic action (Dirichlet's) given in
equation~\eqref{dirichlet}.

  The effective action~\eqref{dirichlet} can be generalised through a
power-law of the function \( | \nabla \phi | \) in the following manner:

\begin{equation}
    S = -\frac{1}{p \chi}\int  |\nabla\phi|^p \, \mathrm{d}^3x -\int \rho\phi \, \mathrm{d}^3x,
\label{p-poisson-action}
\end{equation}

\noindent which after its null variations with respect to the potential
\( \phi \) yields the $p$-Poisson equation~\cite{benedikt2018origin,lindqvist2017notes}:

\begin{equation}
\Delta_p \phi = \nabla \cdot \left( | \nabla  \phi |^{p-2} 
\nabla \phi \right) = \chi \rho,
\label{p-poisson}
\end{equation}

\noindent where \( \chi \) is a coupling constant.  The case \( p=2 \)
reproduces Dirichlet's action~\eqref{dirichlet} and so, Poisson's
equation~\eqref{poisson} when \( \chi = 4 \pi G \).

  One can think of the $p$-Poisson equation (action) as a
generalisation of Newton's theory of gravity and as such, any
phenomenological ideas about generalising Newton's gravity should be
expressed in terms of a $p$-Poisson field equation.  

  The AQUAdratic Lagrangian\footnote{For a point mass source
producing a MONDian gravitational field, the acceleration is given by \(
a =  | \nabla \phi | = \sqrt{G M a_0} / r  \), and so \( a^2 / r \sim |
\nabla { a^2 } |  \sim \nabla \cdot \left( | \nabla \phi | \nabla \phi
\right) \sim G M a_0 / r^3  \sim G \rho a_0 \), which is a $p$-Poisson
equation with \(p=3\).  } (AQUAL)
expression~\citep{aqual} for the MOdified Newtonian
Dynamics\cite{milgrom1983modification,milgrom1983modification2} (MOND) 
at the deep-field regime of approximation, i.e. when the
accelerations are well below the critical value of Milgrom's
acceleration constant \( a_0 \approx 1.2 \times 10^{-10}
\text{m}/\text{s}^2 \), is essentially a $p$-Poisson field equation with
\( p = 3 \) and a coupling constant \( \chi = 4 \pi G a_0 \) -see
e.g.~\cite{milgrom1997nonlinear}.

  The question as to whether the construction of a relativistic theory of
gravity for which its weak-field regime converges to the $p$-Poisson equation
has remained open.  In what follows we will show that it is possible to
construct an action of a relativistic theory of gravity with torsion using
the teleparallel formalism for which its weak-field limit of approximation
yields the $p$-Poisson action shown in equation~\eqref{p-poisson-action}.

The teleparallel formulation of gravity has emerged as a compelling arena
to study extensions of general relativity. In teleparallel gravity,
the gravitational interaction is mediated by the torsion tensor
rather than the curvature tensor \citep{Aldrovandi1994, Arcos1995,
bahamonde2023teleparallel}. The fundamental building block is the
torsion scalar \(T\), which differs from the Ricci scalar \(R\) by a
total divergence \(B\),  in other words: \(R = -T + B\), where \(B\)
is a boundary term. The simplest teleparallel theory, known as the
Teleparallel Equivalent of General Relativity (TEGR), has the Lagrangian
\(\mathcal{L} = T\) and is dynamically equivalent to general relativity
\citep{Hayashi1976}.

The generalisation to \(f(T)\) gravity, where the Lagrangian is an
arbitrary function of the torsion scalar, has attracted considerable
research in cosmology~\citep{Ferraro2007, Bengochea2009, linder2010einstein,
Bamba2011, sandoval2024f} and galactic dynamics~\citep{finch2018galactic}.

A significant subtlety arises in \(f(T)\) gravity: the theory
is not locally Lorentz invariant. The torsion scalar \(T\) depends on
the choice of the tetrad (the vierbein field) used to represent the
metric. Consequently, different tetrads that yield the same metric can
lead to different field equations \citep{Tamanini2012}. This has led to
the classification of tetrads as ``good'' or ``bad'' depending on whether
they yield a consistent set of field equations. For spherically symmetric
space-times, the diagonal tetrad is often ``bad'' in the sense that it
imposes overly restrictive constraints, whereas an off-diagonal tetrad is
``good'' and yields the correct physical dynamics \citep{Tamanini2013,
Boehmer2012}.

The resolution of this tetrad ambiguity is achieved through the covariant
formulation of \(f(T)\) gravity, where the spin connection is treated
as an independent variable alongside the tetrad \citep{Krssak2015,
Krssak2017, Hohmann2018}. In this covariant framework the field equations
are manifestly locally Lorentz invariant, and any tetrad can be used as
long as it is accompanied by the appropriate spin connection.

The present work shows a derivation of the weak-field limit of $f(T)
\propto  -|T|^{p/2} $ gravity, demonstrating its equivalence to the
$p$-Laplacian equation, where $p=2$ corresponds to Poisson's equation or
Newtonian gravity, and $p=3$ reproduces the MONDian logarithmic potential
in the deep-field regime. Section \ref{sec:teleparallel} introduces the
teleparallel formalism and presents the $f(T)$ field equations. Section
\ref{sec:weakfield} provides the crucial derivation showing that \(f(T)
\propto -|T|^{p/2}\) yields the $p$-Poisson action~\eqref{p-poisson-action}
in the weak-field limit of approximation for a static and spherically
symmetric space-time. Finally, Section \ref{discussion} summarises our
findings and discusses avenues for future research.

\section{Teleparallel Gravity and the Torsion Scalar}
\label{sec:teleparallel}

Traditionally, the gravitational interaction is described by the curvature of space-time. In the teleparallel equivalent,  the gravitational interaction is instead described by the torsion of space-time \citep{Aldrovandi1994, Arcos1995}. The fundamental variables are the tetrad fields \(e^a_{\ \mu}\) (also called vierbeins or frame fields), which relate the space-time metric \(g_{\mu\nu}\) to the Minkowski metric \(\eta_{ab}\) through the following relation:
\begin{equation}
g_{\mu\nu} = \eta_{ab} \, e^a_{\ \mu} e^b_{\ \nu}.
\end{equation}

The tetrad is an invertible matrix with inverse \(e_a^{\ \mu}\) satisfying \(e^a_{\ \mu} e_a^{\ \nu} = \delta_\mu^\nu\) and \(e^a_{\ \mu} e_b^{\ \mu} = \delta^a_b\).

The teleparallel connection (the Weitzenböck connection) is defined as:
\begin{equation}
\Gamma^\rho_{\ \mu\nu} = e_a^{\ \rho} \partial_\nu e^a_{\ \mu}.
\end{equation}

This connection has zero curvature but non-zero torsion. The torsion tensor is:
\begin{equation}
T^\rho_{\ \mu\nu} = \Gamma^\rho_{\ \nu\mu} - \Gamma^\rho_{\ \mu\nu} = e_a^{\ \rho} \left( \partial_\mu e^a_{\ \nu} - \partial_\nu e^a_{\ \mu} \right).
\end{equation}

The contorsion tensor is:
\begin{equation}
K^{\sigma}_{\ \ \mu \nu} = \frac{1}{2} \left( T_{\mu \ \ \nu}^{\ \ \sigma} + T^{\nu \ \ \mu}_{\ \ \sigma} - T^{\sigma}_{\ \ \mu \nu} \right).
\end{equation}

The superpotential is:
\begin{equation}
S_a^{\ \mu\nu} = \frac{1}{2} \left( K^{\mu\nu}_{\ \ \ a} - e_a^{\ \nu}
T^{\mu} + e_a^{\ \mu} T^{\nu} \right).
\end{equation}

The torsion scalar is:
\begin{equation}
T = S_a^{\ \mu\nu} T^a_{\ \mu\nu}.
\end{equation}

The Ricci scalar \(R\) of the Levi-Civita connection is related to the torsion scalar by the identity:
\begin{equation}
R = -T + B,
\end{equation}
where \(B = \left( 2 / e \right) \partial_\mu (e T^\mu)\) is a total divergence (boundary term), and \(T^\mu = T^{\nu\mu}_{\ \ \ \nu}\) is the torsion vector.

The effective action for \(f(T)\) gravity is \citep{Ferraro2007, Bengochea2009}:
\begin{equation}
S = \frac{1}{2\kappa} \int  e \, f(T) \, \mathrm{d}^4x -  \int   e \, \mathcal{L}_m \, \mathrm{d}^4x,
\label{ft-action}
\end{equation}
where \(e = \det(e^a_{\ \mu}) = \sqrt{-g}\), \( \kappa \) is a coupling constant such that \(\kappa = 8\pi G / c^4\) in general relativity where \( f(T) = T \), and \(\mathcal{L}_m\) is the matter Lagrangian.

Varying the action \eqref{ft-action} with respect to the tetrad yields
the field equations:

\begin{equation}
4 e^{-1} \partial_\mu \left( e f_T S_a^{\ \mu\lambda} \right) - 4
f_T T^\sigma_{\ \mu a} S_\sigma^{\ \lambda\mu} -  f e_a^{\
\lambda} = - 2\kappa  \Theta_a^{\ \lambda},
\label{ecs-fT}
\end{equation}

\noindent where \(f_T = \mathrm{d}f/\mathrm{d}T\), and 
\(\Theta_a^{\ \lambda}\) is the matter energy-momentum tensor.

\section{The weak-field limit of approximation}
\label{sec:weakfield}

  The static weak-field isotropic metric~\eqref{isotropic} in spherical
Schwarzschild-like coordinates  at \( \mathcal{O}(2) \) of approximation
is given by\cite{mendoza2023metric}: 

\begin{equation}
\mathrm{d}s^2 = A^2(r) c^2 \mathrm{d}t^2 - B^2(r) \mathrm{d}r^2 - r^2
\mathrm{d} \Omega^2.
\label{general-metric}
\end{equation}
\noindent where:
\begin{equation}
A(r) := 1 + \frac{\phi(r)}{c^2}, \qquad B(r) := 1 + \frac{\gamma r}{c^2}
\frac{\mathrm{d}\phi(r)}{\mathrm{d}r}.
\label{metric-wf}
\end{equation}

\noindent Here and in what follows, we assume \( \gamma = 1 \), which
is correct for standard general relativity and also in MOND
as discussed
in~\cite{mendoza2013gravitational}.

  The diagonal tetrad is ``bad'' in the sense that it imposes overly
restrictive constraints on the field equations. As explained in
\citep{Tamanini2013, Boehmer2012}, the standard ``good'' tetrad for a
static, spherically symmetric space-time is the off-diagonal tetrad
given by:

\begin{equation}
e^a_{\ \mu} = 
\begin{pmatrix}
A(r) & 0 & 0 & 0 \\
0 & B(r) \sin\theta \cos\phi &  r \cos\theta \cos\phi & - r \sin\theta \sin\phi \\
0 & B(r) \sin\theta \sin\phi &  r \cos\theta \sin\phi &  r \sin\theta \cos\phi \\
0 & B(r) \cos\theta & - r \sin\theta & 0
\end{pmatrix}.
\label{good-tetrad}
\end{equation}

This tetrad is constructed to be a ``proper tetrad'' in the sense that it does not impose any extra conditions on the form of \(f(T)\). 

For the off-diagonal ``good'' tetrad \eqref{good-tetrad}, and using the
metric in the weak field limit given by equations \eqref{general-metric}
and \eqref{metric-wf}, the weak-field expansion of the torsion scalar is:

\begin{equation}
T \simeq - 2 \, \frac{|\nabla \phi|^2}{c^4} + \mathcal{O}(1/c^6).
\label{To2}
\end{equation}



  For the special case $f(T)= -\left(2/p\right)|T|^{p/2}$, 
equation~\eqref{ft-action} is:

\begin{equation}
S = - \frac{1}{p\kappa} \int  e \, |T|^{p/2} \, \mathrm{d}^4x - \int   e
\, \mathcal{L}_m \, \mathrm{d}^4x.
\label{Tp-action}
\end{equation}

In what follows, we will analyse the action \eqref{Tp-action}
in the weak-field limit of approximation,
for which the determinant of the tetrad is:

\begin{equation}
    e=r^2 \sin (\theta) \left( 1 + \frac{\phi(r)}{c^2} + \frac{\mathrm{d}\phi (r)}{\mathrm{d}r} \left( \frac{r}{c^2} + \frac{r \phi(r)}{c^4}\right) \right).
    \label{detee}
\end{equation}

Using equations~\eqref{To2} and~\eqref{detee} it follows that:

\begin{equation}
    e \, |T|^{p/2} = r^2 \sin(\theta) \left( 2^{p/2} \, \frac{|\nabla \phi|^p}{c^{2p}} +
    \mathcal{O}(1/c^{2p+2}) \right),
\end{equation}

\noindent and then to the lowest perturbation order:

\begin{equation}
S = - \frac{1 }{ \bar{\kappa} p } \int \, |\nabla \phi|^p \,
\mathrm{d}^3x - \int \rho \phi \, \mathrm{d}^3 x,
\label{wf2-Tp-action}
\end{equation}

\noindent with:

\begin{equation}
  \bar{\kappa} := \kappa \left( \frac{ c^4 }{ 2 } \right)^{p/2}.
\label{coupling-constant}
\end{equation}

\noindent Note that the action~\eqref{wf2-Tp-action} is identical to the
$p$-Poisson action presented in equation~\eqref{p-poisson-action}.

\section{Discussion}
\label{discussion}

  We have shown that in the teleparallel formalism to describe gravity
the function \( f(T) \propto - | T |^{p/2} \) yields the non-relativistic 
$p$-Poisson description of gravity at the weakest perturbation order.
Since the $p$-Poisson equation is the simplest extension of 
Poisson's equation, this \( f(T)  \) formulation provides a natural 
generalisation of general relativity, which is recovered for \( p=2 \).

  The deep-field MOND regime is obtained
when \( p= 3 \).  For the case of a point mass source \( M \) (or an
integrated spherical density) the potential and the corresponding
spherically symmetric metric components at \( \mathcal{O}(2) \) of
approximation are given by:

\begin{gather}
  \phi = \sqrt{ GMa_0 } \ln(r/r_*), \\
  A = 1 + \frac{ \sqrt{GMa_0}\ln(r/r_*)}{c^2}, \\
  B = 1 + \frac{ \sqrt{GMa_0}}{c^2},
\end{gather}

\noindent in accordance with the results
of~\cite{mendoza2013gravitational,mendoza2023metric}.

  We will continue to test the theory at galactic and cosmological
levels to see the full viability of the proposed theory and will explore
different avenues in order to find a coherent transition between the 
general relativistic (or Newtonian) \( p =2 \) and the MONDian deep-field 
\( p=3 \) descriptions of gravity (at the non-relativistic and
relativistic regimes).

\section*{Acknowledgements}

Sergio Mendoza wishes to thank Ma. del Rosario Bello Acosta for her
boundless care and gentle strength during the completion of this work,
without which this manuscript would never have seen the light of day.
This work was supported by PAPIIT DGAPA-UNAM grant IN118325. SM and SS
acknowledge support from SECIHTI (26344,1228643).

\bibliographystyle{apsrev4-2}
\bibliography{mendoza-silva}

\end{document}